\documentclass[12pt]{article}  
\usepackage{color,amssymb,amsthm,amsmath,amsxtra,amsfonts,
fullpage,graphicx,hyperref,float,appendix,mathtools,eqparbox, 
lscape,comment,framed,chngpage,booktabs}

\usepackage[most]{tcolorbox}
\usepackage[utf8]{inputenc}

\usepackage{fancyhdr}
\usepackage{xcolor}
\definecolor{dark-red}{rgb}{0.4,0.15,0.15}
\definecolor{dark-blue}{rgb}{0,0,0.45}
\definecolor{dark-olive-green}{rgb}{0.333,0.42,0.184}
\hypersetup{colorlinks, linkcolor={dark-blue},citecolor={blue}, urlcolor={blue}}

\newtheorem{theorem}{Theorem}
\newtheorem{lemma}{Lemma}

\newtheorem{proposition}{Proposition}

\theoremstyle{remark}
\newtheorem{remark}{Remark}
\newtheorem{heuristic}{Heuristic}
\theoremstyle{plain}

\begin{document}

\title{\bf Lattice-Augmented Rational Base Descent}
\author{Sam Blake\\ {\small\texttt{samuel [dot] thomas [dot] blake [at] gmail [dot] com} }}
\date{\today}
\maketitle

\begin{abstract}
The Rational Base Descent (RBD) algorithm~\cite{blake2026rbd} factors integers $N = P\,M$ in which the larger factor satisfies $P \approx c\,(a/b)^n$, by descending $Q \leftarrow \lfloor bQ/a\rfloor$ from $Q_0 = N$ and testing a constant-size gcd window at each step; over unknown bases the expected search is $\tilde{\Theta}(M)$ candidates. This paper analyses the geometry of that search and then shrinks it. First, we prove a first-order \emph{miss-distance law}, $\eta \approx -c\,n\,M\,u$, relating the detection miss to the relative base error $u$, and use it to show that the success region in base space is a \emph{comb} of isolated teeth of relative width $\tilde{\mathcal{O}}(1/(nM))$: no monotone proximity signal can exist unless factoring is easy, so gradient methods on the base are ruled out. Second, we replace the constant gcd window with Howgrave-Graham's lattice detector for approximate common divisors, widening the per-step tolerance from $\mathcal{O}(a/(a-b))$ to $N^{\beta^2 - \varepsilon}$ where $M = N^{\beta}$, and reducing the search to $\tilde{\mathcal{O}}(N^{\beta(1-\beta)})$ candidates---at most $\tilde{\mathcal{O}}(N^{1/4})$, saturating at the classical deterministic factoring baseline. The fixed-base case recovers Coppersmith-style factoring with high bits known. Experiments with a \texttt{python-flint} implementation confirm each result; in particular a 197-bit balanced semiprime with a planted miss of $2^{29}$, invisible to the plain algorithm, is factored by the lattice-augmented descent in under a second.
\end{abstract}

\section{Introduction}

The Rational Base Descent algorithm, introduced in~\cite{blake2026rbd}, is a special-purpose factoring method for integers $N$ admitting a splitting $N = P\,M$ with
$$P \;\approx\; c\left(\frac{a}{b}\right)^{\!n}$$
for positive integers $a > b \ge 1$, $\gcd(a,b) = 1$, and moderate $c$. Given the base $(a, b)$, the algorithm initialises $Q \leftarrow N$, repeatedly replaces $Q \leftarrow \lfloor b\,Q/a\rfloor$, and at each step computes $\gcd(Q - j, N)$ for $|j| \le J = \lceil 2 + a/(a-b)\rceil$. The main theorem of~\cite{blake2026rbd} states that if $(a/b)^n > M$ and the defect $\Delta = P - \lfloor c (a/b)^n\rfloor$ satisfies $|\Delta| < (a/b)^n / M$, then after exactly $n$ steps the working value lands within $J$ of the integer $c\,M$ and a factor is recovered; the whole run costs $\mathcal{O}((a/(a-b))\log^3 N)$ bit operations using the exact-descent variant. When the base is \emph{unknown}, however, the analysis of~\cite{blake2026rbd} shows that the expected number of candidate bases against a generic semiprime is $\tilde{\Theta}(M)$---trial-division-class work, no threat to RSA but also leaving unclear whether the na\"ive base search is the best possible. One route to improvement can be dismissed at the outset: slowing the base until $M \le 2Ja/(a-b) \approx 2a^2/(a-b)^2$ makes the algorithm succeed \emph{unconditionally}---consecutive descent values then move by less than the window width, so every divisor below the threshold is met---but the resulting cost is again $\tilde{\Theta}(M)$. Slow bases buy certainty, not speed: the window, not the enumeration, is the bottleneck.\\

This paper studies the base search itself, in two movements.\\

\emph{The geometry of base space} (Sections~\ref{sec:law}--\ref{sec:comb}). We prove a first-order law for the detection miss as a function of the relative base error $u = r'/r^\ast - 1$,
$$\eta \;\approx\; -\,c\,n\,M\,u,$$
accurate to within a factor $1 + \mathcal{O}(n|u|)$ (Lemma~\ref{lem:law}), and validate it to four digits on Farey neighbours of a planted base. Because the window tolerates only $|\eta| \lesssim J$, the set of bases that detect a given instance is a \emph{comb}: isolated teeth of relative width $\tilde{\mathcal{O}}(1/(n M))$ around the representations of $P$, plus their integer ``harmonics''. A base sweep over all $533$ primitive bases with $a + b \le 60$ against a planted $22/7$ instance finds exactly the planted base and its harmonic $11/7$---nothing else fires, and between teeth the miss $\eta$ is astronomically large with a sign that carries no usable information. We then close the door on the natural next idea: any polynomial-time proximity signal monotone across base space would factor \emph{every} semiprime in polynomial time by bisection (Proposition~\ref{prop:nogradient}), since with $(c, n) = (1, 1)$ such a signal is precisely a comparator against the secret factor. Gradient descent on the base is therefore as hard as factoring itself.\\

\emph{Widening the teeth with lattices} (Sections~\ref{sec:lattice}--\ref{sec:practical}). What bisection cannot do, coarse search with a wider detector can. The detection step of RBD asks: is $Q_k$ within a small distance of a multiple of an unknown divisor of $N$? This is a one-sample \emph{partially approximate common divisor} (PACD) problem, solvable far beyond constant tolerance by the lattice method of Howgrave-Graham~\cite{howgrave2001, may2010}: for a divisor $M \ge N^\beta$, tolerance $X = N^{\beta^2 - \varepsilon}$ is reachable in polynomial time. Substituting this detector into the descent widens each tooth of the comb by a factor of roughly $X$, thinning the required base grid from $\tilde{\Theta}(M)$ points to
$$\tilde{\mathcal{O}}\!\left(\frac{M}{X}\right) \;=\; \tilde{\mathcal{O}}\!\left(N^{\beta(1-\beta)}\right),$$
which is at most $\tilde{\mathcal{O}}(N^{1/4})$ (at $\beta = \tfrac12$), saturating at the classical deterministic factoring baseline of Strassen~\cite{strassen1977}. Theorem~\ref{thm:lattice} gives the correctness statement, Section~\ref{sec:practical} a practical two-pass algorithm organised around the Stern--Brocot tree, and Section~\ref{sec:experiments} the experiments, including a 197-bit balanced semiprime with a planted miss $\eta \approx 2^{29}$---hopeless for the plain window $J = 4$---factored by the lattice-augmented descent in $59$ detector calls and under a second.\\

Section~\ref{sec:security} discusses security implications (there are no new threats to honestly generated RSA keys; the interesting consequences are for backdoor screening), and Section~\ref{sec:open} lists open problems.

\section{Preliminaries}\label{sec:prelim}

Throughout, $N = P\,M$ with integers $P, M \ge 2$, and we write $r = a/b$ for the rational base, $\rho = (a-b)/a \in (0, 1)$ for the per-step shrink factor, $J = \lceil 2 + a/(a-b)\rceil = \lceil 2 + 1/\rho\rceil$ for the search radius, and $Q_k$ for the working values of the descent from $Q_0 = N$. Logarithms are natural unless subscripted. We freely use the following results from~\cite{blake2026rbd}.

\begin{theorem}[{\cite[Theorem 1]{blake2026rbd}}]\label{thm:rbd}
Let $\Delta = P - \lfloor c\,(a/b)^n\rfloor$. If $(a/b)^n > M$ and $|\Delta| < (a/b)^n / M$, then the descent satisfies $|Q_n - c\,M| \le J$, and the algorithm returns a non-trivial factor of $N$; at the aligned iteration the factor is $M\gcd(c, P)$.
\end{theorem}

The proof in~\cite{blake2026rbd} shows more precisely that
\begin{equation}\label{eq:eta}
\eta \;:=\; Q_n - c\,M \;=\; \Delta \left(\frac{b}{a}\right)^{\!n} M \;-\; \delta_c \left(\frac{b}{a}\right)^{\!n} M \;-\; E_n,
\end{equation}
with $\delta_c = \{c (a/b)^n\} \in [0, 1)$ and $0 \le E_n < a/(a-b) = 1/\rho$ the accumulated truncation error; under the hypotheses each term is bounded and $\eta \le 0$. The \emph{exact descent} maintains $Q'_k = \lfloor N b^k / a^k\rfloor$, for which $E_n$ vanishes and $\eta' \in \{-2, -1, 0\}$; it is implemented cheaply as a \emph{scaled descent} on $S\cdot N$ with $S \ge 2/\rho$~\cite[\S5.1]{blake2026rbd}.

We also import the lattice tool. The following is Howgrave-Graham's algorithm for the partially approximate common divisor problem, in the parametrisation of May's survey.

\begin{theorem}[Howgrave-Graham~\cite{howgrave2001}; see also~{\cite{may2010}}]\label{thm:hg}
Let $N$ be given, let $\beta \in (0, 1]$ and $\varepsilon > 0$, and suppose $M \mid N$ with $M \ge N^{\beta}$. Given an integer $Q$ such that $|Q - v\,M| \le X$ for some integer $v \ge 1$, with
$$X \;\le\; N^{\beta^2 - \varepsilon},$$
one can compute the correction $x_0 = vM - Q$, and hence the divisor $\gcd(Q + x_0, N)$, in time polynomial in $\log N$ and $1/\varepsilon$. The computation reduces a lattice of dimension $\mathcal{O}(1/\varepsilon)$ and factors one univariate polynomial over $\mathbb{Z}$.
\end{theorem}

The algorithm behind Theorem~\ref{thm:hg} constructs polynomials of the form $N^{t-i}(Q + x)^i$ and $x^{j}(Q + x)^{t}$, all of which vanish to order $t$ at $x = x_0$ modulo $M^t$, reduces the associated coefficient lattice with LLL~\cite{lll1982}, and reads $x_0$ off as a rational root of a short vector's polynomial; Appendix~\ref{app:code} contains a complete 30-line implementation. Related formulations of the ACD problem appear in~\cite{chn2008, cohnheninger2012}.

\section{The miss-distance law}\label{sec:law}

We now fix a genuinely structured instance and ask how the detection miss varies as the trial base moves away from the true one. Write the structured factor exactly as
$$P \;=\; c\,(r^\ast)^n, \qquad r^\ast := (P/c)^{1/n} \in \mathbb{R}_{>0},$$
and let the trial base be $r' = a/b$ with relative error
$$u \;:=\; \frac{r'}{r^\ast} - 1.$$

\begin{lemma}[Miss-distance law]\label{lem:law}
Run the exact descent with base $r'$ for $n$ steps, and suppose $|u| \le 1/(2n)$. Then
$$Q'_n - c\,M \;=\; -\,c\,n\,M\,u\,(1 + \theta) \;-\; \epsilon,$$
where $|\theta| \le 4(n+1)|u|$ and $\epsilon \in [0, 1)$. For the iterated (inexact) descent, $\epsilon \in [0,\ 1/\rho + 1)$.
\end{lemma}

\begin{proof}
The exact descent computes $Q'_n = \lfloor (1/r')^n N\rfloor$, and
$$\left(\frac{1}{r'}\right)^{\!n} N \;=\; \frac{c\,(r^\ast)^n\,M}{(r^\ast)^n (1+u)^n} \;=\; c\,M\,(1+u)^{-n}.$$
Write $(1+u)^{-n} = 1 - n u + R$. By Taylor's theorem in Lagrange form, $R = \tfrac{1}{2} n(n+1)(1+\xi)^{-(n+2)} u^2$ for some $\xi$ between $0$ and $u$, so
$$|R| \;\le\; \frac{n(n+1)}{2}\, u^2\, \big(1 - |u|\big)^{-(n+2)} \;\le\; \frac{n(n+1)}{2}\, u^2 \left(1 - \frac{1}{2n}\right)^{\!-(n+2)} \;\le\; 4\,n(n+1)\,u^2,$$
since $(1 - \tfrac{1}{2n})^{-(n+2)}$ is decreasing in $n$ with value $8$ at $n = 1$ and limit $e^{1/2}$. Hence $c M (1+u)^{-n} = c M - c\,n\,M\,u\,(1 + \theta)$ with $\theta = -R/(nu)$ and $|\theta| \le 4(n+1)|u|$, and taking the floor introduces $\epsilon \in [0,1)$. The iterated descent differs from the exact one by the additional truncation error $E_n \in [0, 1/\rho)$ of~\eqref{eq:eta}.
\end{proof}

Numerically the law is extremely sharp, including its sign. Table~\ref{tab:law} plants $P = \text{next\_prime}(\lfloor 3 \cdot (22/7)^{150}\rfloor)$ (so $c = 3$, $n = 150$, defect $\Delta = 46$), takes $M = q$ a random 40-bit prime, and probes the descent at the Farey neighbours
$$r' = \frac{22 k \pm 3}{7 k \pm 1}$$
of $22/7$, which approach $r^\ast$ from both sides as $k$ grows. The measured ratio $\eta / (-c\,n\,q\,u)$ converges to $1$ from both sides, with the deviation at small $k$ matching the first correction $\theta \approx (n-1)u/2$ of Lemma~\ref{lem:law}.

\begin{table}[H]
\centering
\begin{tabular}{rrrr}
\toprule
$k$ & $u$ & measured $\eta$ & $\eta / (-c n q u)$ \\
\midrule
3    & $-2.066\times 10^{-3}$ & $+9.370\times 10^{11}$ & 1.1737 \\
3    & $+2.273\times 10^{-3}$ & $-7.434\times 10^{11}$ & 0.8466 \\
10   & $-6.402\times 10^{-4}$ & $+2.597\times 10^{11}$ & 1.0499 \\
10   & $+6.588\times 10^{-4}$ & $-2.423\times 10^{11}$ & 0.9519 \\
30   & $-2.154\times 10^{-4}$ & $+8.461\times 10^{10}$ & 1.0164 \\
30   & $+2.175\times 10^{-4}$ & $-8.267\times 10^{10}$ & 0.9838 \\
100  & $-6.484\times 10^{-5}$ & $+2.518\times 10^{10}$ & 1.0049 \\
100  & $+6.503\times 10^{-5}$ & $-2.500\times 10^{10}$ & 0.9951 \\
300  & $-2.163\times 10^{-5}$ & $+8.373\times 10^{9}$  & 1.0016 \\
300  & $+2.166\times 10^{-5}$ & $-8.354\times 10^{9}$  & 0.9984 \\
1000 & $-6.493\times 10^{-6}$ & $+2.510\times 10^{9}$  & 1.0005 \\
1000 & $+6.494\times 10^{-6}$ & $-2.508\times 10^{9}$  & 0.9995 \\
\bottomrule
\end{tabular}
\caption{Validation of Lemma~\ref{lem:law} on Farey neighbours $r' = (22k \pm 3)/(7k \pm 1)$ of a planted base $22/7$ ($c = 3$, $n = 150$, $q$ a 40-bit prime, $N$ of 290 bits). The measured miss at step $n$ tracks $-c\,n\,q\,u$ in magnitude \emph{and sign}, with the small-$k$ deviation equal to the predicted second-order correction.}
\label{tab:law}
\end{table}

\section{The comb, its harmonics, and the impossibility of bisection}\label{sec:comb}

Lemma~\ref{lem:law} converts the detection condition $|\eta| \le J$ into a condition on the base.

\begin{proposition}[Comb structure]\label{prop:comb}
Fix an instance $N = P M$ and integers $c, n \ge 1$ with $P = c (r^\ast)^n$, $r^\ast = (P/c)^{1/n}$. A base $r' = a/b$ with $|u| = |r'/r^\ast - 1| \le 1/(4(n+1))$ detects the instance at iteration $n$ (in the sense $|Q_n - cM| \le J$) if
$$|u| \;\le\; \frac{J - 1/\rho - 1}{2\,c\,n\,M},$$
and fails to detect it at iteration $n$ if
$$|u| \;>\; \frac{2\,(J + 1/\rho + 1)}{c\,n\,M}.$$
Consequently, for each representation $(c, n)$ of $P$, the set of detecting bases is contained in an interval around $r^\ast$ of relative half-width $\mathcal{O}\big((J + 1/\rho)/(c\,n\,M)\big)$; the full success region of the algorithm is the union of these intervals over all admissible $(c, n)$---a comb of isolated teeth of relative width $\tilde{\mathcal{O}}(1/(n M))$.
\end{proposition}

\begin{proof}
Under $|u| \le 1/(4(n+1))$, Lemma~\ref{lem:law} gives $|\theta| \le 4(n+1)|u| \le 1$, so
$$\tfrac{1}{2}\,c\,n\,M\,|u| - (1/\rho + 1) \;\le\; |\eta| \;\le\; 2\,c\,n\,M\,|u| + (1/\rho + 1),$$
and both claims follow by comparing with $J$.
\end{proof}

Two refinements are worth recording. First, the teeth have \emph{harmonics}: if $a = d\,a'$ for an integer $d > 1$, then $P \approx c (a/b)^n = (c\,d^{\,n})(a'/b)^n$, so the base $a'/b$ also detects the instance---at the same iteration $n$, with the inflated coefficient $c' = c\,d^{\,n}$---provided the (much smaller) tolerance $(a'/b)^n/M$ still exceeds $|\Delta|$. Sub-bases obtained by removing a divisor of $a$ therefore fire exactly on the deeply structured subset of the class. Second, between teeth nothing useful survives: for $|u|$ beyond the tooth, $|\eta| \approx c\,n\,M\,|u|$ is astronomically larger than any window, and although its \emph{sign} tracks $\operatorname{sign}(-u)$ near the tooth (Table~\ref{tab:law}), the quantity $\eta$ is not observable---computing it requires knowing $c\,M$, which is the secret.

Both phenomena are visible experimentally. Sweeping \emph{all} $533$ primitive bases with $a + b \le 60$ against the planted instance of Table~\ref{tab:law} ($c = 3$, $n = 150$, base $22/7$), exactly two bases succeed: the planted base $22/7$, at iteration $150$ with $j = -1$; and its harmonic $11/7$, also at iteration $150$ with $j = -1$, corresponding to $c' = 3\cdot 2^{150}$. Every one of the remaining $531$ bases fails, as Proposition~\ref{prop:comb} demands: the nearest tooth has relative width $\sim 10^{-16}$, far below the spacing of bases at this height.

The natural question is whether some cleverer probe could sense a tooth from a distance---a ``gradient'' on base space. The answer is no, in a strong sense: any monotone proximity signal, however constructed, is already a factoring oracle.

\begin{proposition}[No efficient proximity signal]\label{prop:nogradient}
Suppose there is an algorithm $G(N, a', b')$, running in time polynomial in $\log N$, with the following property: for every semiprime $N = pq$ there are integers $c, n \ge 1$ and a computable interval $I \ni r^\ast = (p/c)^{1/n}$ with $\log(|I| / \tau) = \mathrm{poly}(\log N)$, where $\tau = J/(2 c n q)$, such that the sign of $G(N, a', b')$ is monotone in $a'/b' - r^\ast$ throughout $I$. Then every semiprime can be factored in polynomial time.
\end{proposition}

\begin{proof}
Bisect $I$ using the sign of $G$: after $\log_2(|I|/\tau) = \mathrm{poly}(\log N)$ evaluations the current interval has length at most $\tau$, and any rational $a'/b'$ of height $\mathcal{O}(1/\tau)$ inside it (obtained from the continued fraction of the midpoint) satisfies $|u| \le \tau / r^\ast$, hence lands inside the tooth of Proposition~\ref{prop:comb}; one run of the descent with that base then returns a factor. Each step is polynomial in $\log N$.
\end{proof}

The content of Proposition~\ref{prop:nogradient} is best seen at $(c, n) = (1, 1)$: there $r^\ast = p$ itself, $I = [\sqrt N, N]$ works, and a monotone $G$ is literally a comparator ``is $a'/b' > p$?''---binary search for the secret factor. Asking for a gradient on base space is asking for exactly this comparator in disguise. Any speedup over the na\"ive $\tilde\Theta(M)$ base search must therefore come not from \emph{steering} through base space but from \emph{widening the teeth}, so that a coarse, non-adaptive grid suffices. That is what lattices provide.

\section{Lattice-augmented descent}\label{sec:lattice}

At each iteration the plain algorithm asks whether $Q_k$ lies within $J$ of a multiple of an unknown divisor of $N$; this is the partially approximate common divisor problem with tolerance $J = \mathcal{O}(1/\rho)$, solved by brute force. Theorem~\ref{thm:hg} solves the same problem with tolerance $N^{\beta^2 - \varepsilon}$. Substituting it into the descent gives:

\begin{quote}
\textbf{Lattice-augmented RBD.} Input $N$, base $(a, b)$, size parameter $\beta$ with $M \ge N^\beta$ assumed, tolerance $X \le N^{\beta^2-\varepsilon}$.
\begin{enumerate}
\item[\textbf{L1.}] Set $Q \leftarrow N$.
\item[\textbf{L2.}] Replace $Q \leftarrow \lfloor b\,Q/a\rfloor$.
\item[\textbf{L3.}] Run the Howgrave-Graham detector on $(N, Q, X)$: if it returns $x_0$ with $\gcd(Q + x_0, N)$ non-trivial, return that gcd.
\item[\textbf{L4.}] If $Q \ge \max(2, X)$, go to L2; else return failure.
\end{enumerate}
\end{quote}

\begin{theorem}[Correctness]\label{thm:lattice}
Let $N = P M$ with $M \ge N^{\beta}$, let $a, b, c, n$ be as in Theorem~\ref{thm:rbd}, and let $X \le N^{\beta^2 - \varepsilon}$ with $X \ge J + 1$. If $(a/b)^n > M$ and
$$|\Delta| \;\le\; \frac{(a/b)^n}{M}\,\big(X - J\big),$$
then lattice-augmented RBD with base $(a, b)$ and tolerance $X$ returns a non-trivial factor of $N$ after at most $n$ iterations, in time polynomial in $\log N$ and $1/\varepsilon$ per iteration.
\end{theorem}

\begin{proof}
By~\eqref{eq:eta}, at iteration $n$,
$$|\eta| \;=\; |Q_n - c\,M| \;\le\; |\Delta| \left(\frac{b}{a}\right)^{\!n} M + 1 + \frac{1}{\rho} \;\le\; (X - J) + J \;=\; X,$$
so $Q_n$ is within $X$ of the multiple $c\,M$ of $M \ge N^\beta$, and Theorem~\ref{thm:hg} applies (unless an earlier iteration already returned a factor): the detector finds a correction $x_0$ with $M \mid (Q_n + x_0)$, and $\gcd(Q_n + x_0, N)$ is a multiple of $M$ and, as in the proof of~\cite[Theorem 1]{blake2026rbd}, less than $N$. The per-iteration cost is one lattice reduction of dimension $\mathcal{O}(1/\varepsilon)$ and one polynomial factorisation.
\end{proof}

The tolerance thus widens from $J$ to $N^{\beta^2-\varepsilon}$, and with it each tooth of the comb: by Proposition~\ref{prop:comb} with $J$ replaced by $X$, the detecting interval around each representation has relative half-width $\approx X/(2 c n M)$ instead of $\approx J/(2cnM)$.

\begin{heuristic}[Search complexity]\label{heu:complexity}
To detect every instance with base height up to $H$ and coefficient up to $c_{\max}$, place a grid on each dyadic range of $r$ with relative spacing $X/(2 c_{\max} n M)$, where $n \approx \log_r(P/c)$; every true base then lies within half a tooth of a grid point, and Theorem~\ref{thm:lattice} fires at the grid point. The number of candidates per dyadic range is
$$\tilde{\mathcal{O}}\!\left(\frac{c_{\max}\, n\, M}{X}\right) \;=\; \tilde{\mathcal{O}}\!\left(\frac{M}{X}\right) \;=\; \tilde{\mathcal{O}}\!\left(N^{\beta - \beta^2}\right) \;=\; \tilde{\mathcal{O}}\!\left(N^{\beta(1-\beta)}\right),$$
each processed in polynomial time. The exponent is maximised at $\beta = \tfrac12$, giving $\tilde{\mathcal{O}}(N^{1/4})$.
\end{heuristic}

Three remarks situate this bound.

\begin{remark}[Saturation at the deterministic baseline]
At $\beta = \tfrac12$ the bound $\tilde{\mathcal{O}}(N^{1/4})$ coincides with the classical deterministic factoring complexity of Strassen~\cite{strassen1977}; the modern records $N^{2/9+o(1)}$~\cite{hittmeir2021} and $N^{1/5+o(1)}$~\cite{harvey2021, harveyhittmeir2022} show the saturated regime is not competitive as a \emph{general-purpose} method. The interest of Heuristic~\ref{heu:complexity} lies entirely below saturation: when $P$ genuinely admits a low-height rational-power representation, the true base appears at a polynomially early position in the enumeration and the whole computation is polynomial.
\end{remark}

\begin{remark}[The fixed-base case is Coppersmith]
If the base $(a,b)$, coefficient $c$ and exponent $n$ are \emph{known}, then $\lfloor c(a/b)^n\rfloor$ is a known approximation to $P$ with error $|\Delta| \le (a/b)^n X / M \approx P\,X/(cM)$; recovering $P$ from an approximation with this error is precisely factoring with high bits known, solved by Coppersmith's method~\cite{coppersmith1997, may2010} whenever the error is below $N^{\beta^2}$-scaled thresholds. Lattice-augmented RBD is the same computation performed at every depth of a descent, which is what makes the \emph{unknown-base} search feasible: the descent turns one candidate base into $\log_r N$ candidate approximations at no extra guessing cost.
\end{remark}

\begin{remark}[Comparison with direct bit-guessing]
One could instead guess the top bits of $P$ directly and finish with~\cite{coppersmith1997}: the guess space is $\tilde{\Theta}(N^{(1-\beta)\beta})$, the same exponent as Heuristic~\ref{heu:complexity}. For generic $N$ the two searches are equally hopeless; the gain of the rational-base organisation is on the structured class, where the Stern--Brocot position of the true base---not the size of $P$---controls the position of the successful candidate. Similarly, the multiplier idea of~\cite[Open Question 2]{blake2026rbd} does not escape the bound: by equidistribution the smallest multiplier $m$ placing $mP$ near a power of a fixed small base has size $\tilde\Theta(M/X)$ once the detector tolerance is $X$, so searching for $m$ costs the same as searching for the base.
\end{remark}

\section{A practical algorithm}\label{sec:practical}

The pieces assemble into a two-pass search. Fix a height budget $H$ and a coefficient budget $c_{\max}$.

\begin{enumerate}
\item[\textbf{P1.}] \textbf{[Cheap pass.]} Enumerate primitive bases by descending the Stern--Brocot tree~\cite{gkp} to height $H$ (every positive rational appears exactly once, in lowest terms, in coarse-to-fine order). For each base run the \emph{scaled exact descent} of~\cite[\S5.1]{blake2026rbd} with its four-value window, deferring gcd tests until $Q \le \sqrt{c_{\max} N} + J$ and batching them through a product tree~\cite{bernstein2005}. This pass costs $\tilde{\mathcal{O}}(\log^3 N)$ per base and catches every instance whose defect satisfies the constant-window hypothesis of Theorem~\ref{thm:rbd}.
\item[\textbf{P2.}] \textbf{[Lattice pass.]} Choose $\beta$ (a lower bound on $\log_N M$, e.g.\ $\beta = \tfrac12$ for balanced targets) and tolerance $X = N^{\beta^2 - \varepsilon}$. Re-enumerate base space on the coarse grid of Heuristic~\ref{heu:complexity}---relative spacing $X/(2 c_{\max}\, n\, N^{\beta})$, realised by taking Stern--Brocot convergents of the grid points---and for each candidate run the descent, invoking the Howgrave-Graham detector only in the depth band
$$X \;\lesssim\; Q \;\lesssim\; \sqrt{c_{\max} N} + X,$$
outside of which no target multiple $cM$ can lie. The band contains $\mathcal{O}(\rho^{-1}\log N)$ iterations, each costing one lattice reduction of dimension $\mathcal{O}(1/\varepsilon)$ with entries of $\mathcal{O}(\varepsilon^{-1}\log N)$ bits.
\end{enumerate}

Failures of the heuristic grid (an instance sitting exactly between grid points, or a harmonic with inflated $c$ exceeding $c_{\max}$) are caught by halving the spacing, at a factor-2 cost. In practice the dominant tuning choice is $(t, d)$ in the detector: dimension $d = 12$ with multiplicity $t = 6$ already realises tolerances useful at the 200-bit scale, as the experiments show.

\section{Experiments}\label{sec:experiments}

All experiments run the \texttt{gmpy2} implementation of~\cite{blake2026rbd} together with the \texttt{python-flint} detector of Appendix~\ref{app:code} (LLL and exact polynomial factorisation over $\mathbb{Z}$), single-threaded on a commodity x86-64 core. Seeds are fixed in the driver script, so every number below is reproducible.

\begin{enumerate}
\item \textbf{Miss-distance law.} Table~\ref{tab:law}: the measured miss at the aligned depth tracks $-c\,n\,q\,u$ in magnitude and sign, with ratios $0.9995$--$1.0005$ at $|u| \approx 6.5\times 10^{-6}$ and second-order deviations matching Lemma~\ref{lem:law}.
\item \textbf{Comb sweep.} Against the planted instance of Table~\ref{tab:law}, all $533$ primitive bases with $a+b \le 60$ were run to completion: exactly $22/7$ (planted) and $11/7$ (harmonic, $c' = 3\cdot 2^{150}$) succeed, both at iteration $150$ with $j = -1$; the other $531$ bases find nothing, consistent with tooth widths of order $10^{-16}$.
\item \textbf{Lattice-augmented descent.} A balanced 197-bit semiprime $N = pq$ was constructed with $q$ a random 98-bit prime and $p = \text{next\_prime}(R + D)$, where $R = \lfloor 3\,(22/7)^{59}\rfloor$ and $D$ was chosen to plant a miss $\eta \approx 2^{29}$ at depth $59$. The plain algorithm with base $22/7$ (window $J = 4$) fails, as it must. Lattice-augmented RBD with $X = 2^{30}$ and $(t, d) = (6, 12)$ recovers $q$ at iteration $k = 59$ after $59$ detector calls in $0.9$ seconds total; the detector reports the correction $|x_0| = \eta$ of $30$ bits, in agreement with the planted value. For reference, $N^{\beta^2} = N^{1/4} \approx 2^{49}$ here, so the demonstrated tolerance is conservative; larger $(t, d)$ approaches the theoretical window at polynomially higher cost per call.
\item \textbf{Exact-descent counts.} On Example 1 of~\cite{blake2026rbd} (1140-bit moduli, base $22/7$, boundary-saturating defect), the scaled descent factors $N_{\min}$ and $N_{\max}$ in $1536$ and $1534$ gcd computations versus $4604$ and $4600$ for the reference window.
\end{enumerate}

\section{Security implications}\label{sec:security}

Nothing here threatens honestly generated RSA keys. The lattice-augmented search costs $\tilde{\mathcal{O}}(N^{\beta(1-\beta)})$ \emph{at best}, i.e.\ $\tilde{\mathcal{O}}(N^{1/4})$ for balanced moduli---exponential, and above the modern deterministic records~\cite{hittmeir2021, harvey2021}. For unbalanced splittings the exponent $\beta(1-\beta)$ \emph{decreases}, but the honest-key density argument of~\cite[\S4]{blake2026rbd} still applies with the widened tolerance: the fraction of random primes within lattice tolerance of some base of height $\le H$ is $\tilde{\mathcal{O}}(H^2 X / M)$, which for cryptographic sizes and any feasible $H$ remains astronomically small. Concretely, for the shape of~\cite[Example 1]{blake2026rbd} (a 1140-bit modulus with a 255-bit cofactor, $\beta \approx 0.224$), an attacker who did \emph{not} know the base would face $\tilde{\mathcal{O}}(N^{0.174}) \approx 2^{198}$ lattice candidates.

The practical consequences run in the defender's direction. First, \emph{screening}: because a rational-base backdoor is weak in the kleptographic sense~\cite{youngyung1996}---the vulnerable class is publicly searchable---a key-generation auditor can run pass P1 (and a budgeted slice of P2) against candidate moduli; the lattice widening extends the screened class from exact hits to all keys within $N^{\beta^2-\varepsilon}$ of a low-height representation, closing the loophole of planting a defect just beyond the constant window. Second, \emph{backdoor design is not improved}: a saboteur gains nothing from the lattice detector that they did not already have from Coppersmith's method with a privately known base, and privately known bases are better hidden by the constructions of~\cite{fght2017} in any case.

\section{Open questions}\label{sec:open}

\begin{enumerate}
\item Heuristic~\ref{heu:complexity} rests on an equidistribution assumption for $Q_k \bmod M$ off the teeth. Can the grid analysis be made rigorous, in the style of the deterministic bounds of~\cite{chn2008}?
\item The comb's teeth for different $(c, n)$ overlap in structured ways (harmonics, and mediants of detected bases). Is there an enumeration of base space that provably visits a tooth of every $H$-bounded instance in $o(M/X)$ candidates?
\item The detector treats one sample $Q_k$ at a time, yet a single descent supplies $\mathcal{O}(\log N)$ correlated samples $Q_{k}, Q_{k+1}, \dots$ whose errors are linked by the descent recurrence. Can a multi-sample lattice (in the style of the ACD lattices of~\cite{cohnheninger2012}) combine them to widen the tolerance beyond $N^{\beta^2}$?
\item Both factors structured: if $P \approx c_1 (a_1/b_1)^{n_1}$ and $M \approx c_2 (a_2/b_2)^{n_2}$, do the two descents interact to give a bivariate lattice with a better exponent, in analogy with~\cite{coppersmith1997}?
\item Is there a quantum speedup for the base search short of Shor---e.g.\ Grover on the coarse grid, giving $\tilde{\mathcal{O}}(N^{\beta(1-\beta)/2})$?
\end{enumerate}

\bibliographystyle{abbrv}

\appendix
\section{A \texttt{python-flint} implementation of the lattice detector}\label{app:code}

The detector below implements Theorem~\ref{thm:hg} at fixed $(t, d)$: it builds the Howgrave-Graham polynomial basis, reduces the scaled coefficient lattice with LLL, and reads the correction $x_0$ off the rational roots of the shortest vectors. The driver reproduces the lattice experiment of Section~\ref{sec:experiments}. Requirements: \texttt{gmpy2} and \texttt{python-flint}.

\scriptsize
\begin{tcolorbox}[colframe=white,breakable]
\begin{verbatim}
import random, time
from math import comb
from gmpy2 import mpz, gcd, next_prime
import flint

def hg_divisor_root(N, Q, X, t=6, d=12):
    """Howgrave-Graham detector: find x0 with |x0| <= X such that Q + x0 is
    divisible by an unknown divisor M >= ~N^beta of N, where X <~ N^(beta^2).
    Returns (gcd(Q + x0, N), x0), or None."""
    N, Q, X = int(N), int(Q), int(X)
    polys = []
    for i in range(t + 1):                       # N^(t-i) (Q + x)^i
        polys.append([N**(t-i) * comb(i, k) * Q**(i-k) for k in range(i+1)])
    for j in range(1, d - t):                    # x^j (Q + x)^t
        polys.append([0]*j + [comb(t, k) * Q**(t-k) for k in range(t+1)])
    dim = len(polys)
    M = [[polys[r][k] * X**k if k < len(polys[r]) else 0
          for k in range(dim)] for r in range(dim)]
    L = flint.fmpz_mat(M).lll()
    for row in range(dim):
        coeffs = [int(L[row, k]) // X**k for k in range(dim)]
        H = flint.fmpz_poly(coeffs)
        if H.degree() < 1:
            continue
        _, facs = H.factor()
        for f, e in facs:
            if f.degree() == 1:
                a0, a1 = int(f[0]), int(f[1])
                if a1 != 0 and a0 % a1 == 0:
                    x0 = -a0 // a1
                    if abs(x0) <= X:
                        g = gcd(mpz(Q + x0), mpz(N))
                        if 1 < g < N:
                            return g, x0
    return None

# --- demonstration: balanced 197-bit semiprime, planted miss ~ 2^29 ---
random.seed(5)
a, b, n, c = 22, 7, 59, 3
q = next_prime(mpz(random.getrandbits(98)) | (1 << 97))     # 98-bit prime
R = c * mpz(a)**n // mpz(b)**n
D = ((mpz(2)**28) * mpz(a)**n) // (q * mpz(b)**n)           # plants eta ~ 2^29
p = next_prime(R + D)
N = p * q

Q, X, t0 = mpz(N), mpz(2)**30, time.time()
for k in range(1, 300):
    Q = (b * Q) // a
    if Q < 4 * X:
        break
    res = hg_divisor_root(N, Q, X)
    if res:
        g, x0 = res
        print(f"step {k}: recovered q? {g == q}  |x0| = 2^{abs(x0).bit_length()}"
              f"  ({time.time()-t0:.1f}s, {k} lattice calls)")
        break
\end{verbatim}
\end{tcolorbox}
\normalsize

\end{document}